\newif\iffulledition 
\fulleditionfalse 

\def\year{2023}\relax

\documentclass[letterpaper]{article} 

\usepackage{aaai22}  

\usepackage[hyphens]{url}  

\usepackage{times}  
\usepackage{helvet}  
\usepackage{courier}  
\usepackage{graphicx} 
\graphicspath{ {figures/} }
\usepackage{tabularx}
\usepackage{makecell}

\usepackage{natbib}  
\usepackage{caption} 
\DeclareCaptionStyle{ruled}{labelfont=normalfont,labelsep=colon,strut=off} 

\usepackage{xurl}
\usepackage{booktabs}

\def\mytitle{Understanding the Online Incel Community: Through the Lens of Banned Users and Claimed Migration of Such Users to Dark Web}

\begin{document}

\title{\mytitle}

\author {
    Daisy Rayner,\textsuperscript{\rm 1}
    Haiyue Yuan, \textsuperscript{\rm 1}
    Shujun Li \textsuperscript{\rm 1}
}
\affiliations {
    \textsuperscript{\rm 1} Institute of Cyber Security for Society (iCSS) \& School of Computing, \\ University of Kent, London and South East University Group, Canterbury, CT2 7NP, UK\\
    daisyrayner@icloud.com, h.yuan-221@kent.ac.uk, S.J.Li@kent.ac.uk
}

\maketitle

\begin{abstract}
The incel movement is a growing misogynistic online community whose digital aggression is increasingly manifesting in real-world violence. The poorly moderated online spaces allow for the radicalisation of vulnerable young men and polarise their world view to one of victimhood and isolation. This research aims to investigate the content moderation on incels.is, the most active online incel forum in 2021 (and likely remains so until now), and to explore the impact of banning users as a means to control extreme online behaviours. As part of the impact analysis, it also attempts to identify possible evidence supporting the claims that banned users (and other more extreme members of the incel community) have been migrating to the dark web to avoid such moderation. By collecting over 4 million online posts and leveraging a range of data analytic techniques including simple descriptive statistics, sentiment analysis and topic modelling based on natural language processing (NLP) methods, and also qualitative analysis, we observed two key findings. First, as an internal moderation mechanism banning users was not used to decrease detrimental content within the incel online community, but as a way to preserving the identity of the archetypal incel as a misogynistic virgin. Second, minimal incel activity was found on the dark web, indicating that the claimed migration has likely not happened yet.
\end{abstract}

\section{Introduction}
\label{sec:introduction}

An incel, or `involuntary celibate', is an individual who considers themself unable to find a sexual partner despite their efforts. The portmanteau emerged in 1993 when a woman known only as `Alana' created an online space for fellow incels to find comfort in a community of like-minded individuals. The community has since taken a darker turn, now home to a group of female-hating men forcing the group into the wider `manosphere'. The manosphere comprises online content produced by members of misogynistic groups including `Pick Up Artists' and `Men Going Their Own Way', all interconnected through their misogyny, opposition to feminism and loose ties to alt-right ideologies~\cite{Ging-D2019}.

While there are incels who join the community for innocent companionship and support, there is a large portion who use the platform as a way to spread anti-feminist philosophies and promote traditionalist ideals in which women are homemakers and act as subservient members of society. These individuals have also expressed an obsession with female virginity, suggesting that non-virgin women should play a role in the redistribution of sex to provide incels with the sexual partners they believe they deserve. An inability to achieve such aims yields nihilism, with the `blackpill' ideology (derived from the cult film `The Matrix') adopted to suggest that there is no hope for incels as they have supposedly not won the `genetic lottery'~\cite{Price-H2021}. The inadequacy felt by incels manifests as a hatred for women, whom they repeatedly dehumanise by branding them as `femoids' (female humanoids) or `toilets' to describe them as little more than receptacles for male bodily fluids. Their anger is also directed at males they consider genetically superior -- `chads' -- though to a much lesser extent~\cite{Tranchese-A2021, Chang-W2022}.

Physical attacks perpetrated by incels have been becoming increasingly common, with the 2021 Plymouth shooting perpetrated by Jake Davison acting as a more recent tragic reminder of the real-world violence manifested from this online community~\cite{PlymouthShooting2021}. The poor moderation of online incel community can lead to the radicalisation of vulnerable young men, with previous attempts to control incel content unsuccessful: closing down the r/incels subreddit led to a migration to incel-specific forums, with some suggesting that the community has adopted sites on the dark web, though such claims have been unsubstantiated~\cite{Hoffman-B2020}. Alternative approaches to moderation are therefore necessary in order to better control the content available, including the internal moderation by site moderators to remove extreme content or to ban the most threatening members.

However, to the best of our knowledge, research on internal moderation and banned users of the online incel community and their impact remains very limited. Banned users from different incel online communities can be interpreted as those individuals who post `rule-breaking' content such as something seemingly innocent to external viewers (e.g., bragging about past sexual experiences), as well as the content that is racism and bullying. It can be assumed that at least a portion of the banned users are responsible for some of the most extreme content posted on the incel online community, and that some of such banned users may have migrated to the dark web. However, we have not noticed any past research that investigated banned users in online incel community and their possible migration to the dark web.
In order to fill these research gaps, we report our work that aims to answer the following research questions (RQs):
\begin{itemize}
\item \textbf{RQ1}: What can we learn about banned users' behaviours compared with other members of the incel online community by observing their online activity on surface web?

\item \textbf{RQ2}: What activity or activities led to users getting banned from online incel forums?

\item \textbf{RQ3}: Have (banned) incels migrated to the dark web?
\end{itemize}

To answer the RQs, we firstly focused on surface web to look at the activity landscape of incels by based on a large-scale dataset collected from incel.is, the most active incel forum since 2021. Quantitative data analysis based on natural language processing (NLP) techniques were carried out to conduct sentiment analysis and topic modelling to get insights into whether the behaviours of banned users differed from other members of the community and to the extent the banning measures appeared warranted and effective. In addition, qualitative analysis helped identify some core reasons behind the bans. Furthermore, we investigated how the `dark web' has been discussed within the online incel community and looked into a number of dark web sites revealed on the surface web to establish an understanding of the previously unsubstantiated claims of incel activities on the dark web, which can potentially reflect responses of some banned users to the exclusion on the surface web.

The rest of the paper is organised as below. Section~\ref{sec:background} introduces the background of incel in terms of its ideology and development, related violence incidents, and current status of moderation of incel community. Section~\ref{sec:related_work} presents related research work in terms of evolution of incels, incel community, and content moderation from a technical perspective. Section~\ref{sec:methodology} explains our methodology in detail, followed by data analysis results and main findings in Section~\ref{sec:results}. The last section concludes this paper with some further discussion and future research directions.

\section{Background}
\label{sec:background}

Since the initial emergence of the incel community, the incel movement has established itself across numerous platforms including several incel-related subreddits on Reddit. One of the most populated subreddits was r/incel, which was shut down due to the illicit nature of a portion of the posts including posts questioning how to commit rape without detection. r/braincels was created in its place, which was then quarantined in 2018 and then deleted in September 2019~\cite{Copland-S2020}. This period of quarantine coincides with the creation of the incel forum `incels.me', which was subsequently deleted when administrators recognised the toxic community it was hosting~\cite{Loos-L2019}. Again, the community re-emerged as `incels.co', to then be replaced by the now active `incels.is'. There are further forums dedicated to the ideology such as `incels.net' and `blackpill.club', though `incels.is' was the site with the highest activity in 2021~\cite{Pelzer-B2021} and likely remains so since then. In addition to specific forums, the community has appeared across multiple social media sites including Facebook, Twitter and YouTube, as well as image boards such as 4Chan. The recurring trend of closure and resurfacing demonstrates the tenacity of the community, and reinforces the idea that inceldom will not simply `go away'~\cite{Ribeiro-MH2021b}.

It is imperative that the severity of the community is not undermined simply for existing in the digital world. Its aggression and threatening behaviour manifests in real-world violence, such as the 2014 Isla Vista shooting perpetrated by Elliot Rodger~\cite{isla_vista_shooting_2014}, the subsequent 2018 Toronto van attack by Alek Minassian~\cite{toronto_van_attack} and more recently the 2021 Plymouth shooting carried out by Jake Davison~\cite{PlymouthShooting2021}. Each attacker shared the characteristic that they frequented on these online incel spaces, whether that being in the form of YouTube content creation or becoming emersed in messaging sites such as 4Chan~\cite{Regehr-K2022}. More worrying is the martyrdom received following the incidents: within the online incel community those who carried out mass attacks were hailed as saints, to the extent that Minassian was inspired by Rodgers to become violent himself~\cite{Baele-SJ2021}. In fact, there is now a general debate as to whether or not the extent of violence warrants inceldom to be treated as a terrorist movement~\cite{Hoffman-B2020}.

Despite repeated attempts to close down the online incel community, inceldom has been able to thrive in poorly moderated online spaces such as their dedicated forums. The poor moderation of these forums has been brought to the forefront of the media following the recent incel-related attack, e.g., around the current discussions in the UK on the proposed Online Safety Bill. This UK bill released in May 2021 would place legal liability on site owners who allow the production of illegal or harmful material, meaning that incel forums may soon face consequences for the content they hold. However, this is unlikely to come to fruition for a number of years, during which time these sites remain unmoderated and free to radicalise the vulnerable. Awareness of such a bill is important to contextualise these incel forums as it may impact on their ability to continue the way in which they function in the future~\cite{Crawford-G2021}.

\section{Related Work}
\label{sec:related_work}

\subsection{Characteristics of the Incel Community}

The multiple violent attacks perpetrated by members of the incel community warrant in-depth research to better understand who was/is part of this group and how they behave(d), so that future attacks related to the ideology can be prevented. In a 2019 study, Jaki et al.~\cite{Jaki-S2019} sought to widen the understanding around the characteristics of the incel community, with an emphasis on their group dynamics. They studied the incels.me forum, using a combination of keywords analysis and NLP to find that the use of language is the primary method of creating a strong sense of community, with neologisms and aggressive language demonising and excluding the out-group while bonding the in-group. Their analysis also showed a demographic profile of an adolescent and less educated male. In addition, through a qualitative analysis of 100 threads, they saw little evidence supporting the belief that a predominantly white community. Contrarily, some more recent survey-based studies found that the incel group was indeed predominantly white~\cite{Regehr-K2022, Hoffman-B2020}.

\subsection{Evolution of Inceldom and the Manosphere}

Apart from research on the incel community's characteristics, other research has been conducted to study the community's evolution in terms of learning about its relationship with the manosphere, and investigating the change of language use over time on various platforms. \citet{Farrell-T2019} investigated the position of the incel community on Reddit within the wider manosphere, created nine lexicons manually and used  NLP techniques to establish the portion of data falling into each lexicon. Similarly, \citet{Ribeiro-MH2021a} investigated the migration of men between subgroups of the manosphere. Their findings showed that users shifted from older incel groups such as `Men Going Their Own Way' (MGTOW) to newer ones. They also noticed a shift from Reddit to incel-specific forums, which led to an increase in the toxicity of the language, demonstrating the recurring suggestion that `deplatforming' a community is ineffective. In a later study, \citet{Ribeiro-MH2021b} found that, although this implication is used to demonstrate that a reduction in moderation leads to an increase in toxicity, it is unclear whether the reverse will be true for internal moderation (i.e., if increasing moderation can reduce toxicity within these specific forums).

\citet{Gothard-K2021} studied the linguistic differences in the incel community on Reddit over time using the rank-turbulence divergence. By comparing the rank distributions of bigrams and trigrams of a list of terms in the incel corpus versus the distributions in a random corpus, they identified the most incel-biased term is ``woman’’, which confirmed the toxic and misogynistic environment of the online incel community, and this further supports the suggestion of neologisms within the community. Another major finding is that the closure of one incel-related subreddit led to the spike in incel-specific lexicon in the replacement subreddit, followed by a stabilisation in the frequency of the lexicon's use, suggesting that the language used by incels remained consistent despite attempts to remove the community from one source. A further interesting discovery is a spike in the number of posts at the time of real-world incel-related events, such as an increase in the number of posts following the 2018 Toronto van Attack~\cite{toronto_van_attack}. This spike in activity relating to this event is also mirrored across other platforms such as on YouTube. \citet{Papadamou-K2021} collected YouTube videos and related comments to identify that incel-related activity was on the rise, and had been increasing over the last decade. Similarly, the incel content on YouTube was further examined in~\cite{Mamie-R2021}, leading to observed overlaps between the incel community, other subgroups of the manosphere and alt-right content, facilitated by the YouTube algorithm. It demonstrates the increased audience reaches of incel content on YouTube, and thus calling for the need for improved content moderation.

\subsection{Content Moderation}

As mentioned, past studies consistently suggested that attempts to shut down the incel community is ineffective as they simply reform on different platforms. However, \citet{Ribeiro-MH2021b} suggested that this form of moderation was less ineffective as previously thought, after finding that a migration from subreddits to incel-specific forums led to decreased activity and an increase in radical and toxic content. The work is consistent with what \citet{Gothard-K2021} suggested regarding the increase of toxic content. Their study still leaves unanswered questions regarding the efficacy of internal moderation as opposed to community-level moderation. In regards to content moderation, automatic techniques using machine learning have also been proposed~\cite{Jaki-S2019}.

\subsection{Large-scale Studies of Online Incel Community}

To the best of our knowledge, there is only very limited research similar to our work. \citet{Russo-G2022} conducted a large-scale study to compare behaviours of banned users on three subreddits (r/The\_Donald, r/GenderCritical, and r/Incels) and three fringe platforms (thedonald.win, incels.co, and ovarit.com) they migrated to after being banned. The results indicate that the antisocial behaviour on a fringe platform can `spills over' onto Reddit through users active on both platforms. There is also evidence that such spillover intensifies with the increase of users' engagement time and exposure to the fringe platforms.

More recently, a technical report from the Centre for Countering Digital Hate (CCDH)~\cite{CCDH-2022} presents a large-scale study of 1,183,812 posts on an incel forum between January, 2021 and July, 2022. By using web scraping, keywords analysis and statistical analysis, this study confirms the scale of the studied online incel community, which received an average 2.6 million visits a month, while this reached 7.6 million per month for the wider incelosphere network of online forums. The analysis of posted content reveals that the core group poses a clear and present danger to woman and young men, as well as emerging threats to children. In addition, the report urges mainstream platforms such as YouTube and Google to deplatform, downrank and shutdown relevant websites and channels to close pathways to the incelosphere and to reduce its spread and influence.

Although we used a similar approach to collect and analyse large-scale online posts, our work focuses on investigating behaviours and possible migration to the dark web of banned users in the online incel community, as well as aiming to elaborate the causes of getting banned via a qualitative approach to examine banned users' posts.

\section{Methodology}
\label{sec:methodology}

In this section, we explain our methodology to study the RQs on users banned from the online incel community and the claimed migration of (banned) incels to the dark web.

\subsection{Comparative Behavioural Analysis}
\label{sec:comparative_analysis}

Based on past research~\cite{Pelzer-B2021} and our Google searches, incels.is and incels.net were identified as the two most active incel online websites. As of 15th January, 2023, there were 5.1M posts with 237.1K threads on the most popular section of the incels.is site `Inceldom Discussion'. incels.net had a considerably smaller number of posts than incels.is. Therefore, for RQ1 and RQ2, we decided to take incels.is as the target forum to learn more about banned users of the online incel community. We firstly used web scraping to retrieve data from incels.is, followed by a data cleansing process. Then, we applied simple descriptive statistical analysis and some data visualisation method to analyse the data collected. Finally, more advanced NLP-based techniques including sentiment analysis and topic modelling were applied to conduct more in-depth analysis to compare behaviours of banned users and those of average users on incels.is. For RQ3, incels.is did not support native searches, so we resorted to incels.net and general Google searches instead. More details are described in the following subsections.

\subsubsection{Data Collection and Cleansing}
\label{sec:data_collection}

When we collected our data, the `Inceldom Discussion' section was the most populated area of incels.is with the most posts, therefore it could provide the best insight into the general behaviour of incels. Hence, we selected this subsection for web scraping. The open-source Java HTML parser library jSoup (\url{https://jsoup.org/}) was used for web scraping, where each thread in the selected subsection were iterated through, using HTML element class names to collect the following data: post subject, post content text, timestamp, and the author's username and ban-status (i.e., whether or not the user was banned). More details can be found in Table~\ref{tab:html}.
The collected data is stored in an Microsoft Excel spread sheet file for further processing and analysis.

\begin{table}[!htb]
\centering
\caption{HTML element names used for web scraping}
\label{tab:html}
\begin{tabular}{cc}
\toprule
\textbf{HTML element class name(s)} & \textbf{Data type} \\
\midrule
\texttt{p-title-value} & post subject\\
\midrule
\texttt{bbWrapper} & post content text\\
\midrule
\texttt{username} & author's username\\
\midrule
\makecell{\texttt{userTitle}\\\texttt{message-userTitle}} & author's ban-status\\
\midrule
\texttt{u-dt} & timestamp\\
\bottomrule
\end{tabular}
\end{table}

When a user replied to a post, a copy of the text from the previous post was included in the reply, so there is a great deal of repetition of content that can lead to unreliable analysis of the reply as a new post. Therefore, a data cleansing process is needed to keep the non-repetitive content of a reply only. By observing the replies on the forum, we noticed that the actual content of a reply can be extracted using a regular expression of \texttt{((?!.*(?<=Click to expand...).*).*)} as the reply text is always followed by the phrase ``Click to expand''. In addition, replies that contain only media items such as still images and/or videos generated blank posts in the data collection process, and these blank posts were removed from the data collected. At the end, the collected data was further cleaned using the Stanford CoreNLP library~\cite{Manning-CD2014} to tokenise and lemmatise the post text to facilitate sentiment analysis and topic modelling tasks.

\subsubsection{Sentiment Analysis}
\label{sec:method_sentiment}

The main aim of sentiment analysis is to classify the sentiment status of a given piece of text, and it is useful to infer the emotional status of the author. In this study, the sentiment analysis module in the Stanford CoreNLP library~\cite{Manning-CD2014} was used. The sentiment score of each sentence in a post was calculated using the Stanford Sentiment Treebank (SST)~\cite{sentiment_tree} for greater accuracy. It is regarded as a more appropriate approach for this study as it takes the word order into consideration and is more suitable for shorter texts than other bag-of-words approaches. The output of the sentiment analysis module is a non-numeric expression of sentiment, ranging from ``very negative'' to ``very positive''. A numerical value was assigned to each sentence of a post to represent its sentiment, where -2 representing `very negative', -1 for `negative', 0 for `neutral', 1 for `positive' and 2 for `very positive'. The overall sentiment score of a post was calculated by adding the numeric sentiment scores of all its comprising sentences. This approach allows to capture the fact that multiple negative (or positive) sentences create a more negative (positive) post, and a close-to-zero score indicates a neutral or more mixed sentiment~\cite{Socher-R2013}.

\subsubsection{Topic Modelling}
\label{sec:method_topic}

Topic modelling is used to automatically discover main topics from a collection of texts in order to help determine the whole corpus's semantic structures. BERTopic~\cite{Grootendorst-M2022} is a topic modelling method that infers the meaning of certain words based on their positions within a sentence, and to provide greater contextual understanding than other traditional models through attention to the sentence structure. We decided to use BERTopic for our topic modelling task, considering the fact that a large number of incel-specific lexicon have been invented by the online incel community. Further, c-TF-IDF (class-based term frequency-inverse document frequency) was applied to show only the most relevant terms. To complement the topics found with BERTopic, a library Gensim (\url{https://pypi.org/project/gensim/}) was used to create topic clusters as well as to represent the most salient terms shared between topics, as recommended by some researchers for analysing multiple short posts within a thread~\cite{Yan-X2013}.

\subsection{Supplementary Qualitative Analysis}
\label{sec:qualitative_analysis}

In addition to the automated computational analysis explained above, we also conducted some qualitative analysis based on a small number of selected posts to produce supplementary evidence. Using the same approach outlined in Section~\ref{sec:data_collection}, posts under the `Ban Appeals' section of incels.is were collected and cleaned. Then a three-staged methodology based on grounded theory was used, beginning with open coding to identify repeating themes. Following this was axial coding, in which subcategories were found, and finally selective coding to encapsulate a wider number of categories~\cite{Corbin-J1990}. 

\subsection{Dark Web Migration Analysis}
\label{sec:migration_analysis}

A search-based approach was carried out to learn about the current status of incel activity on both the surface web and the dark web, aiming to determine the existence of incel activity on the dark web as well as to enrich the results obtained based on data from incel.is on the surface web.

We firstly conducted many surface web searches using Google's search engine to identify active incel online websites and related social media accounts to learn about the wider incel activities on the surface web, followed by performing a native search on incels.net, the other active online incel forum we identified, to learn about online incels' attitudes towards the dark web to establish the general understanding of their willingness to migrate their incel-related activities to the dark web.

Through the Google searches, we also identified a number of dark web search engines, which were later used to search for incel-specific keywords, including ``blackpill'', ``incel'', ``inceldom'', and ``foid'',  ``femoid'', to establish an understanding of incel activities on the dark web. These keywords where chosen as their relevance to the incel community and the regularity with which they appear in the incel lexicon, as demonstrated in the research literature~\cite{Farrell-T2019, Squirrel-T2018}. By comparing the incel activities on the surface web with those on the dark web, our aim is to learn about the current status of how and to what extent (banned) incels have migrated from the surface web to the dark web.

\section{Results and Discussion}
\label{sec:results}

\subsection{RQ1: Comparing Behaviours of Banned and Other Users of incels.is}
\label{sec:comparing_analysis_results}

In this subsection, we report our findings about banned users on incels.is by comparing their behaviours with other incels of the same forum.

\subsubsection{Number of Posts}

In total, there are 4,232,020 posts collected from 7th November 2017 until 27th November 2021.
Information about each user was collected from the section of incels.is `Registered Members', including data regarding the user name, user status, number of posts authored by the user, and total time online. We observed that 0.8\% of the users were responsible for 58\% of the posts, indicating a hyper-active core of the whole incel community on this incel forum. This echoes a similar observation reported in~\cite{CCDH-2022}: 406 out of 17,118 (around 2\%) members on an undisclosed online incel forum contributed 74.6\% of all posts.


As shown in Table~\ref{tab:number_posts}, all collected posts were categorised into two types: \emph{Type 1}: posts authored by banned users; \emph{Type 2}: posts authored by unbanned users.

\begin{table}[!htb]
\centering
\caption{The number of posts per type}
\label{tab:number_posts}
\begin{tabular}{cc}
\toprule
\textbf{Post Type} & \textbf{Number of Posts (\%)}\\
\midrule
Type 1 & 505,460 (11.9\%) \\
Type 2 & 3,726,560 (88.1\%) \\
\bottomrule
\end{tabular}
\end{table}

As shown in the table, banned users contributed to 11.9\% of all posts. Although the percentage is not high, the impact of banning users can be big since this percentage could let many users on incel.is be exposed to posts of banned users. If banned users indeed had more extreme views, their speeches may have influenced other users to become more extreme. This can potentially lead to a `chain' reaction so that more and more users need banning, causing a substantial reduction of the community, the amount of content available, and even leading to the collapse of the the community.

\subsubsection{Activities Over Time}

The incel community experienced several fluctuations in activity, which was studied in the literature focusing on the migration of incels to other platforms following the closure of one platform~\cite{Ribeiro-MH2021b}. By visualising incels' online activities over time, we had some interesting observations that have not been previously reported.

\begin{figure}[!htb]
\centering
\includegraphics[width=\linewidth]{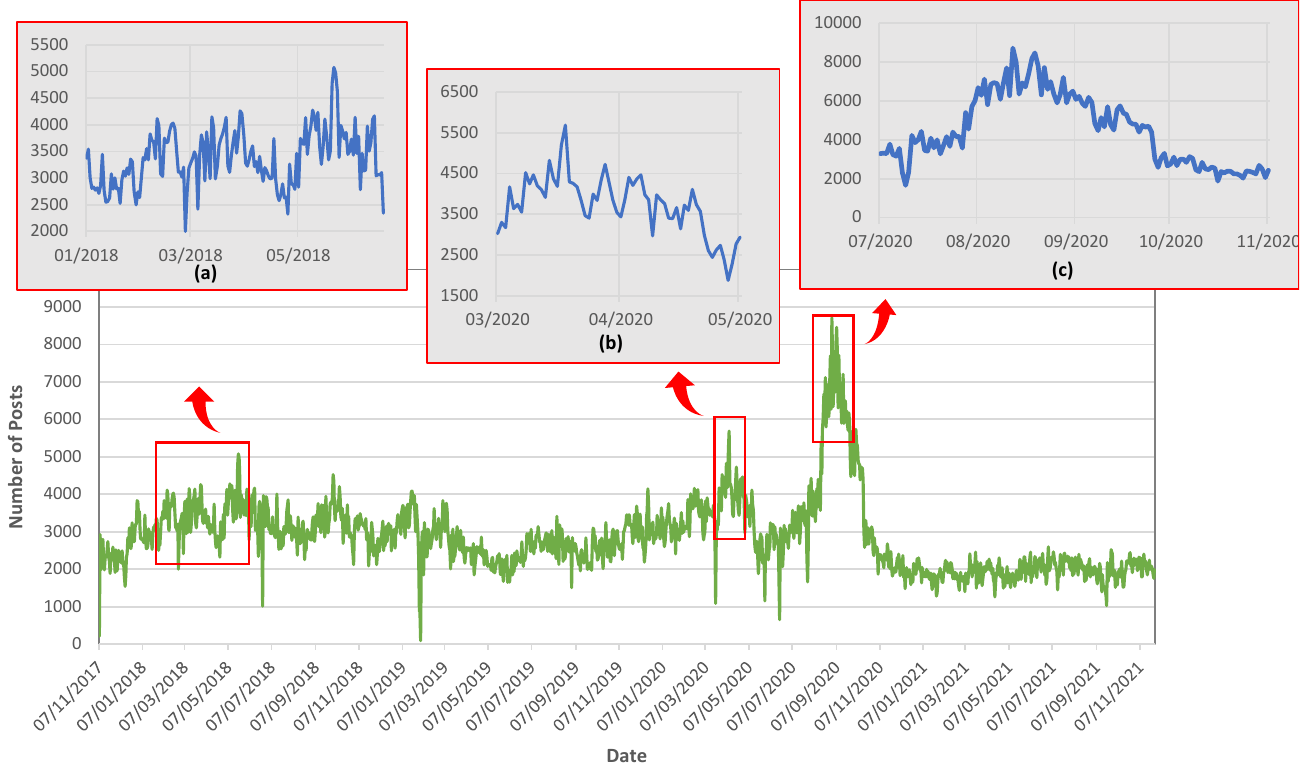}
\caption{Post activity of all users over time}
\label{fig:post_activity_all}
\end{figure}

\begin{figure}[!htb]
\centering
\includegraphics[width=\linewidth]{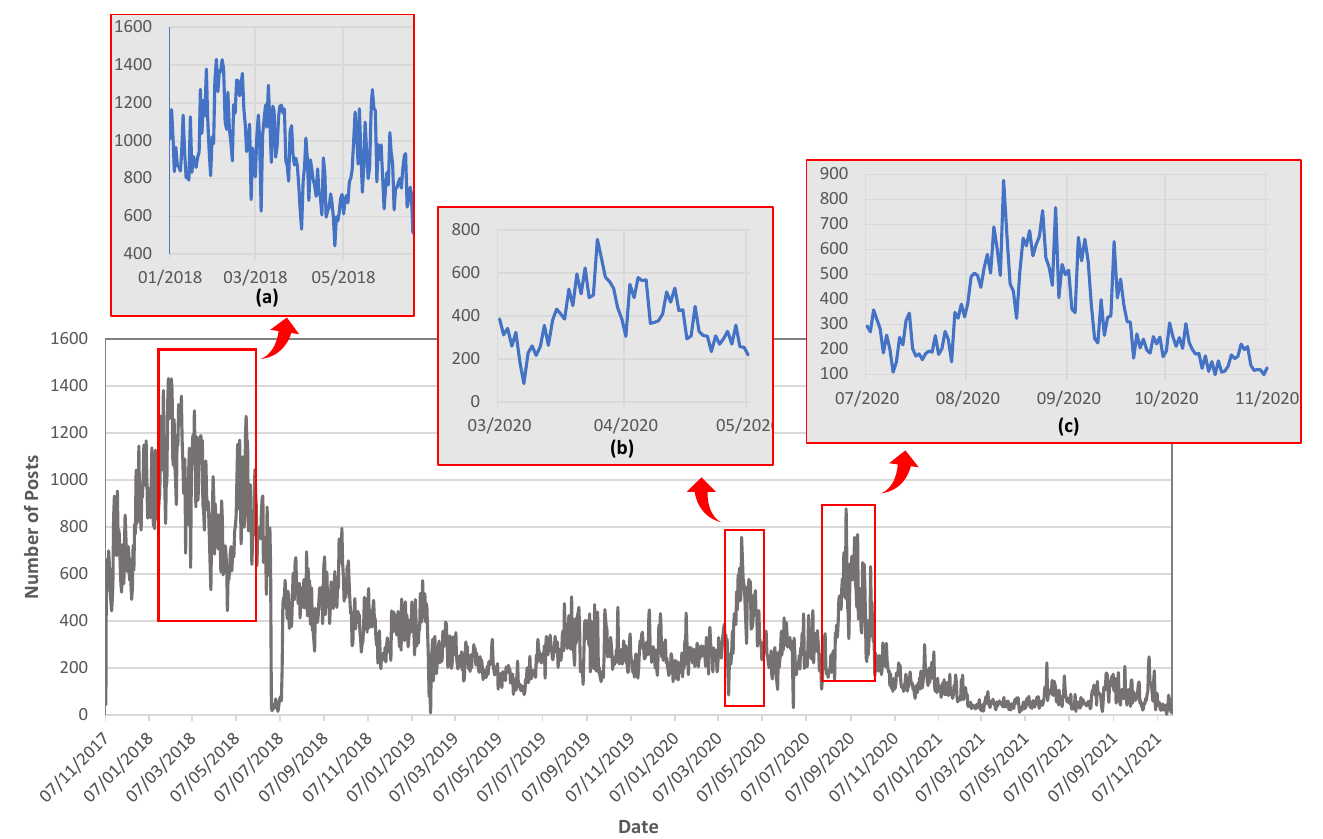}
\caption{Post activity of banned users over time}
\label{fig:post_activity_banned}
\end{figure}

Figures~\ref{fig:post_activity_all} and \ref{fig:post_activity_banned} illustrate the number of posts authored by all users and band users, respectively, since the forum's creation date until November 2021, where the x-axis represents the date and the y-axis denotes the number of posts on each date. The plots show some obvious spikes. For one of the spikes in May 2018, we show it more clearly in a zoom-in subplot (a) of Figure~\ref{fig:post_activity_all} to show the pattern more clearly. This spike was obviously triggered by the Alek Minassian Toronto van attack on 23rd April 2018, as the daily number of posts started increasing after that date, reached its peak within a week in early May, and then gradually decreased towards the end of June. This correlation between the incident and the increased activity of the incel community is consistent with what was reported by~\citet{Gothard-K2021}.

In comparison, as shown in Figure~\ref{fig:post_activity_banned}, a similar trend can be observed from posts authored by banned users from April to June 2018. However, as highlighted in the zoom-in subplot (a) of Figure~\ref{fig:post_activity_banned}, the number of posts authored by banned users also shows an even bigger spike in January 2018, prior to the attack in April. This pattern does not exist in the overall pattern of all users, as shown in Figure~\ref{fig:post_activity_all}. This indicates a different type of behaviours of banned users and other users. One speculation could be that the spike simply represents an accumulation of posts that were made by users who had gone on to be banned at a later date, e.g., if a user got banned in March 2021 can have all their posts marked as banned including those before the ban date.

\begin{figure}[!htb]
\centering
\includegraphics[width=\linewidth]{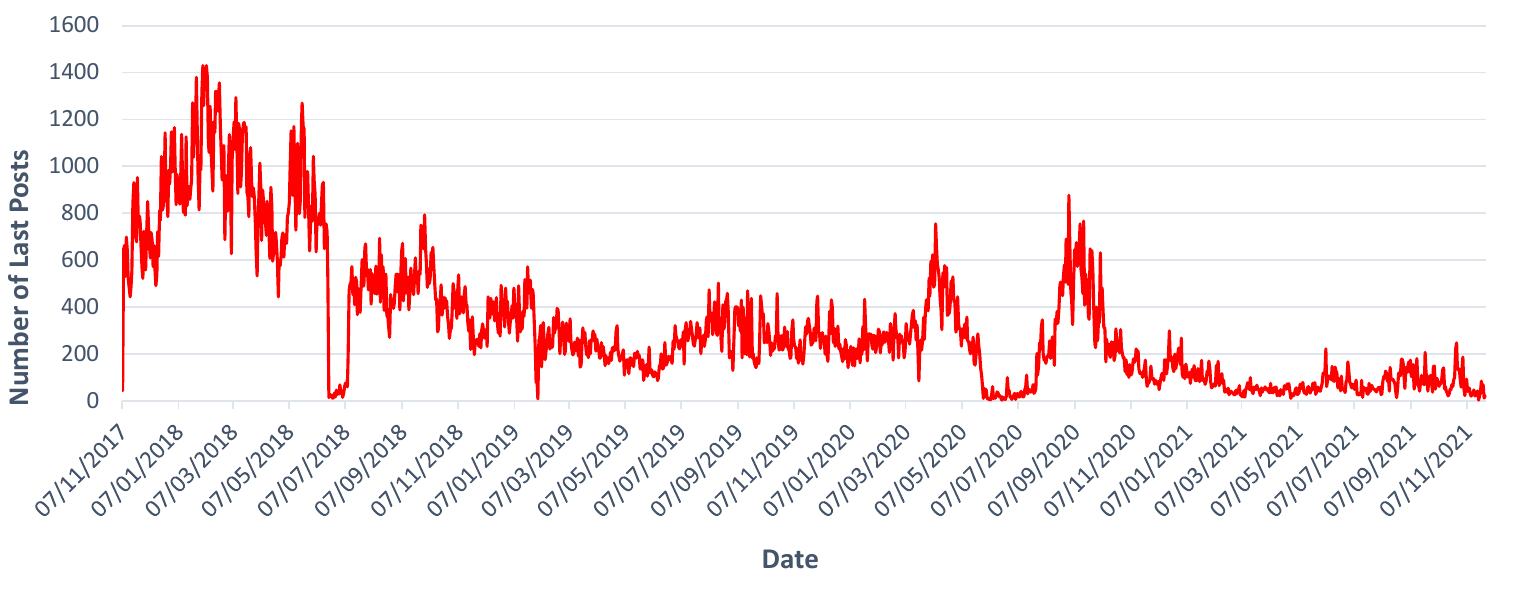}
\caption{The number of banned users over time}
\label{fig:activity_last_posts}
\end{figure}

To further explore this, we looked at the number of users getting banned over time (see Figure~\ref{fig:activity_last_posts}). The date on which an user made the final post is used as an estimation of when the user was banned. Based on this, if two users made their last posts on the same date, we assume the number of users getting banned on that date is 2. There is a spike in the number of users banned during the time frame corresponding with the dramatic peak shown in the activity of banned users in subplot (a) of Figure~\ref{fig:activity_last_posts}. This indicates that the spike in banned users is indeed likely due to the fact that more `rule breaking' content was produced during this period of time. The reason for increased moderation during this period of time is unclear. A potential explanation is that the moderators of the forum recognised that the community was under scrutiny following the ban of the r/incels subreddit in November 2017. Thus, in an attempt to protect the reputation of the community, the moderators may have been stricter with the content they allowed users to produce.

A further interesting reflection is the increased activity observed in late March 2020 as illustrated in subplot (b) of Figure~\ref{fig:post_activity_all}. The increased activity could be interpreted as a result of the COVID-19 lockdowns in Europe, which happened largely in March 2020. This interpretation is based on the reported observation that a significant portion (43\%) of online incels are from Europe, as revealed in~\cite{ADL-2020}. This observation is consistent with a finding reported in~\cite{Vu-A2020} regarding a surge in incel activity during the COVID-19 pandemic. It is unsurprising, when considering a survey~\cite{Morton-J2021} that found 34.6\% of incels were feeling a greater level of isolation, which could have driven them to become more involved with their online community.

In addition, it is worth noting that, as illustrated in sub-plot (c) of Figure~\ref{fig:post_activity_all}, the general online activity of all incels reached a bigger peak in August and September 2020 after the initial peak in March 2020, which is consistent with findings reported by~\citet{Davies-G2021}. This second peak related to the COVID-19 pandemic also exists for banned users (see sub-plot (c) of Figure~\ref{fig:post_activity_banned}). This phenomenon could be explained as the consequence of the first wave of reopening of the society in that period of time. \citet{Davies-G2021} suggested that incels felt positive about the pandemic as it caused the rest of the society to experience the same isolation they experience daily. Thus, the reopening of the society may have made them feeling once again more isolated, therefore driving them to resort to the online incel community for comfort more again.

\subsubsection{Sentiment Change over Time}

In this subsection, we report how banned users of incels.is perceived the COVID-19 pandemic as well as the diverse perceptions on the topic within the incel community.

\begin{figure}[!htb]
\centering
\includegraphics[width=\linewidth]{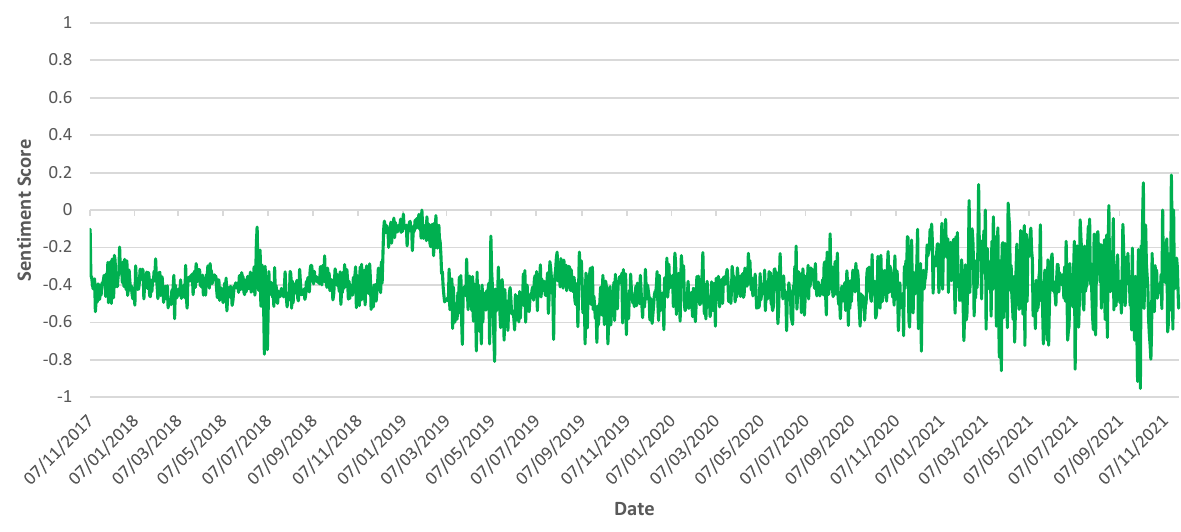}
\caption{The average sentiment of banned users over time}
\label{fig:sentiment_analysis}
\end{figure}

As mentioned earlier in Section~\ref{sec:method_sentiment}, the sentiment for each sentence has five categorical values, ranging from -2 to 2, and the sentiment score for each post was the sum of sentiment scores of its all comprising sentences. Here, we calculated the average sentiment score of banned users on daily basis and aim to show the general trend. As depicted in Figure~\ref{fig:sentiment_analysis}, it reveals a general tendency of negative content (i.e., an average sentiment score below 0 most of the time). The average sentiment score dropped sharply around June and July 2018, from around -0.1 to a low of -0.8, and such a sudden drop may be related to the Toronto van attack in April 20218. In a recent study, \citet{Davies-G2021} found that 50.8\% of incels had reported an increased feeling of resentment after an incel attack and a large group of the incels questioned had enjoyed the idea of the out-group feeling threatened by the incel community. Differently, \citet{Jaki-S2019} suggested that the incel group had felt increasingly isolated following an attack because it increased the social stigma surrounding the community, claiming that they felt misrepresented by the media. Based on these arguments, the sharp drop of the average sentiment score could be a reflection of these contradictory views towards the attack. From February 2021 to November 2021, we observed more polarising in the banned users' sentiment, where there is a greater fluctuation between content described as negative and positive.

Furthermore, we looked at the individual behaviour of each banned user by comparing their sentiment over time. 33\% of banned users saw a decrease in sentiment from their first post to the last one, with only 20.5\% showing an increasing trend. This observation may reinforce previous work, suggesting that there may be an echo chamber affecting online incel forums as users are influenced to become more negative following their time on such forums~\cite{Jaki-S2019}. It indicates the influential power within these forums to potentially radicalise individuals who frequently visit such forums~\cite{Hoffman-B2020}. Furthermore, this behaviour of a decreasing sentiment over time could alternatively suggest that, as a user continues to post, they are able to post increasingly negative content without repercussions, indicating there is little concern about facing any consequences of their posts. 

Though several insights can be drawn from the sentiment analysis, it should not be done without considering its limitations. Firstly, the method used to calculate the sentiment score of each post is an amalgamation of the sentiment expressed in each sentence, meaning a post expressing both positive and negative sentiment may come across as more neutral than it is in reality. Secondly, the sentiment analysis method does not consider the topic of discussion. For example, sentiment analysis would not reflect the intricacies of schadenfreude, with incels regularly expressing joy when imagining the downfall of the out-group~\cite{Conley-J2021}.

\subsubsection{Topics Discussed by Banned Users}

This part of the study examines the topics discussed by the banned users, aiming to provide a better understanding of the behaviour of banned users, which can subsequently inform better internal measures of content moderation.  

\begin{figure*}[!tb]
\centering
\includegraphics[width=0.8\linewidth]{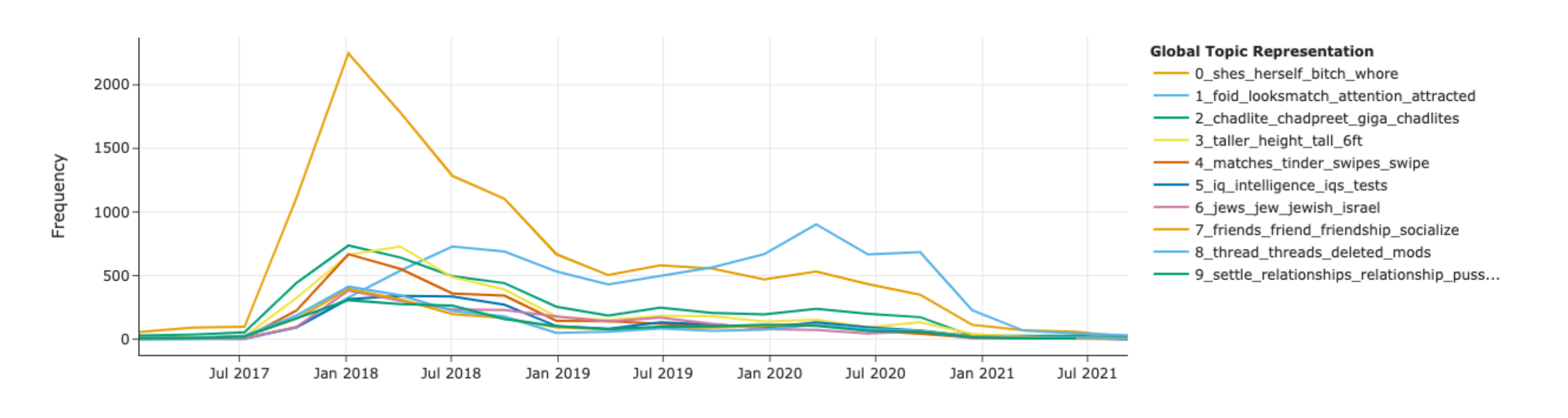}
\caption{Topics discussed by banned users over time}
\label{fig:topics}
\end{figure*}

As shown in Figure~\ref{fig:topics}, the top ten topics (see Table~\ref{tab:topics_vocabulary} for the full list of keywords for each topic) consistently contain key words pertaining to women, describing them as `whores', as well as discussion about `height', `chads' and `foids'. This is consistent with prior work~\cite{Farrell-T2019} outlining the importance of neologisms within the community, employing an alternative method to show the lexicons used with human errors and biases removed. Further, the prevalence of discussions about females reinforces the fact that misogyny is a central topic within the community. Another important observation is the references to `chads', which is similar to findings in~\cite{Jaki-S2019}. This is also the evidence that it is incels' intention to create an out-group of `sexually superior' males.

\begin{table}[!tb]
\centering
\small
\caption{Keywords of the top ten topics}
\label{tab:topics_vocabulary}
\begin{tabularx}{\linewidth}{c X}
\toprule
\textbf{Topic \#} & \textbf{Keywords} \\
\midrule
1 & shes, herself, bitch, whore, slut, boyfriend, bf, cute, pic, pics\\
\midrule
2 & floids, looksmatch, attention, attracted, makeup, dogs, whores, dog, evil, disgust\\
\midrule
3 & foid, looksmatch, attention, attracted, makeup, dogs, whores, dog, evil, disgust\\
\midrule
4 & taller, height, tall, 6ft, heightmogged, heightmog, inches, tallest, tallfags, inch\\
\midrule
5 & matches, tinder, swipes, swipe, swriping, experiments, dates, swiped, messages, bots\\
\midrule
6 & iq, intelligence, iqs, tests, test, lowiq, lower, highiq, dumb, lowest\\
\midrule
7 & jews, jew, jewish, isareal, zionist, zionists, israeli, jewtube, jewsel, holocaust\\
\midrule
8 & friends, friend, friendship, socialize, friendships, inteaction, socializing, acquaintances, friendless, interactions\\
\midrule
9 & thread, threads, deleted, mods, replies, megathread, posts, spamming, mod, bumped\\
\midrule
10 & settle, relationships, relationship, pussy, cheat, marry, females, settling, sexually, willing\\
\bottomrule
\end{tabularx}
\end{table}

It is worth noting that topic of `virginity' and its related keywords are missing from the topic modelling results. It seems that banned users appeared to act less like a `support group' and more like a `hate group', with their central themes no longer focusing on their supposed primary issue of virginity but instead acting as a platform on which to discuss their hate for others in society.

Another observation is a clearly noticeable gap between the frequencies of topics discussing women and other topics especially after January 2019. Moreover, Figure~\ref{fig:topics} also illustrates the change of topics discussed over time. Topic 2 overtook Topic 1 in its frequency in September 2019. This continued to a peak in frequency in April 2020, coinciding with the COVID-19 lockdown period. The language used in Topic 2 is clearly much more emotive, with `dog', `evil', `disgust' and `foids' used to describe women. The increasing violent of languages towards misogyny may be the cause of getting these members banned later by the online communities.

\subsection{RQ2: Why Users Getting Banned}
\label{sec:qualitative_analysis_results}

The incels.is forum allows banned users to submit an appeal on its `Ban Appeals' section of incels.is. An investigation of this section was extremely enlightening with regards to the reasons why users can get banned. We started by performing an initial examination to summarise a number of reasons such as `accusations of larping', `against looks theory', `approached women', `bluepill', `claimed to not be incel', `gay bait content', `violent content', `porn content', `ideology', `insulting members', `personal attack', `race bait', `trolling', `spamming'. In total, we identified 98 reasons in the first round of analysis. By establishing connections and examining similarities among them, these were further narrowed down to the following seven key reasons:

\paragraph{\textbf{Requested by the user:}}
The majority of responses were from users who had actively asked the moderators to ban them from the site due to its consequences on their mental health. Thus, this indicates that moderation is unsuccessful in removing content which would have detrimental effects on the user's mental health, yet recognises the damaging nature of the posts.

\paragraph{\textbf{Bragging:}} 
This is regularly used reason, whether regarding sexual experiences or physical qualities.

\paragraph{\textbf{Preservation of the incel identity and the protection of the incel ideology:}}
If the validity of the individual as an incel was questioned, such as by the suggestion that they had previously had sexual encounters, then this would result in a ban. Additionally, there were instances of female or gay incels being banned despite considering themselves involuntarily celibate as they did not fit the archetypal incel identity. In addition, any indication that an incel's ideology differed from that generally accepted was also not allowed, such as those hinting at `bluepilled' ideas or sharing positivity within the forum. Together, these `broken rules' indicate that the moderation within the forum is primarily to maintain the forum's legitimacy as an exclusively incel space.

\paragraph{\textbf{Content:}}
The content itself of some posts also resulted in a ban, including those containing `trolling' (i.e., creating provocative posts in order to rouse a reaction). This meant that any `race baiting' was not allowed, perhaps explaining why some researchers found that there was limited racism on incel forums. There were instances in which posts containing `illegal' content were banned, such as mentions of illegal drugs or explicit calls for violence. Through banning such `illegal' content, it may lead to an impression that these forums are not as harmful as originally thought, and casting doubts on whether legal measures such as the UK's Online Safety Bill will be effective in maintaining safety on regulating online incel forums. With these forums already moderating illegal content, it is implied that the danger of these forums is instead from their ability to polarise the incels' world view and radicalise them against society. Thus, it is appropriate to consider alternative approaches in an attempt to moderate these forums instead of legal litigation.

In addition to the above four key reasons, there are other three more obvious ones that are self-explanatory: \textbf{Spam}, \textbf{Ban evasion}, and \textbf{Account inactivity}.

A final point of interest pertains to the moderators themselves. Of the ten moderators on the forum, one had the `banned' status at the time of research. This calls into question the legitimacy of the moderation process. Though the ban does not always appear to protect against morally dubious behaviours (e.g., receiving a ban for not being an incel is not protecting against something objectively `wrong'), it is abnormal for a person to enforce rules if they are unable to follow themselves.

\subsection{RQ3: The Status of Incels Migration to the Dark Web}
\label{sec:migration_analysis_results}

As reported in Section~\ref{sec:comparing_analysis_results}, we have observed that a large number of users were banned between 2017 and 2021. A portion of the banned users posted extreme content on the incel online community. The assumption is that such banned users might have to migrate to the dark web to continue their activities, however, such claim seems so far unsubstantiated. In this subsection, we present our work of carrying out a search-based study to shed light on incels' activity on the dark web.

\subsubsection{What Has Been Said about the Dark Web on the Surface Web?}

\begin{figure}[!tb]
\centering
\includegraphics[width=.8\linewidth]{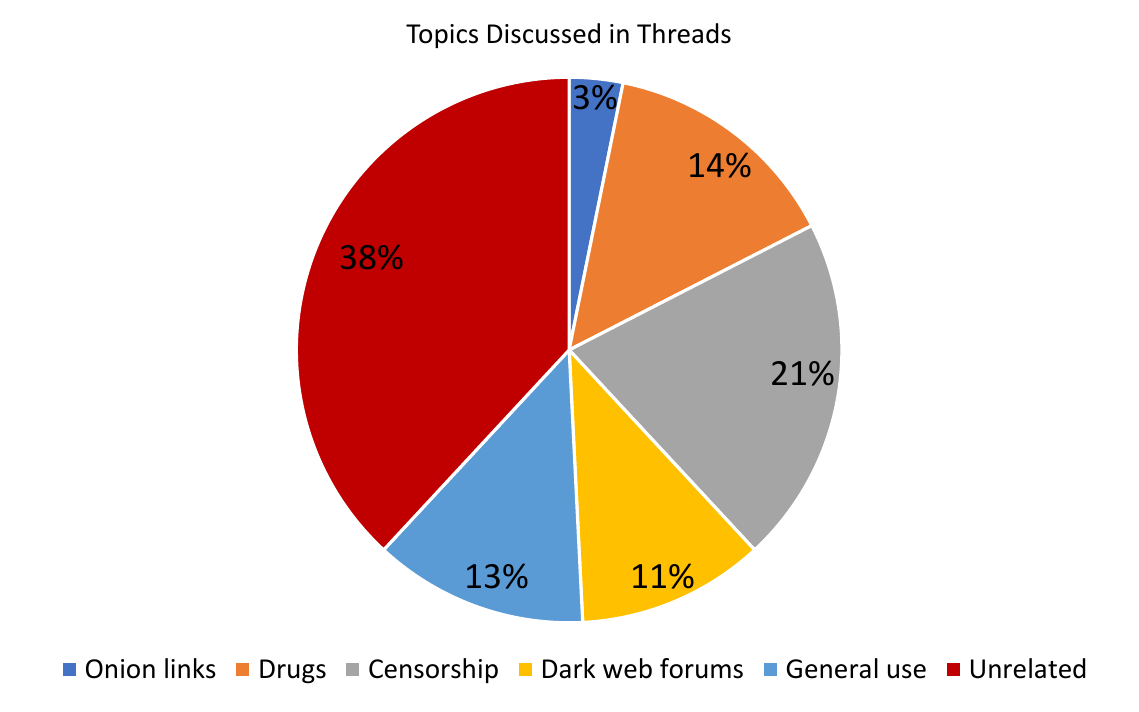}
\caption{A pie chart showing statistics of dark web related posts based on Google search results}
\label{fig:piechart}
\end{figure}

As mentioned earlier in this paper, incels.is and incels.net were two of the most active online incel forums. As incels.is does not support native web search, we only performed a native search on incels.net. As shown in Figure~\ref{fig:piechart}, the results reveal that a substantial portion of incels' discussions regarding the dark web are related to concerns that their community is being -- or will soon be -- subject to great censorship from an external source (i.e., the government or police). The native search of the incels.net forum provided only two posts containing links to darknet websites, though the search provided useful insights into the users' attitudes about the dark web. Notably, about 20\% of users mentioned the dark web to express concerns regarding censorship, which echos the findings from the work of~\citet{Hoffman-B2020} that indicates that several incels commented about their belief that the FBI were watching the community. This may reflect the more widely held belief in the community that inceldom as an ideology is being censored due to their links with violent attacks and extreme rhetoric.

In general, the conversations observed mentioned a need in the future to move their community to the dark web to avoid further moderation, such as the closure of the r/incel subreddit. Thus, it is suggested that such measures are yet to be taken by the community, further demonstrated in the posts in the category `Dark web forums'. In one instance, concerns regarding censorship manifested as attempts to find forums on the dark web where they could operate under greater anonymity, though it was claimed that the only incel-dedicated forum on the dark web was extremely inactive with only four users.

A further interesting discovery is the regular mention of using the dark web as a means to access illegal drugs. This can be seen a testament to the poor mental health often considered a typical trait in incels, and is also a worrying demonstration of the way in which the internet further mediates mental decline within the community. As mentioned by an incel in the study carried out by \citet{Jaki-S2019}, even those within the community understand that, ``this site isn't good for anyone's mental health, let's be real.''

Furthermore, through the native search, a number of onion (darkweb) links were discovered when searching the incels.net forum. Several links were not functional, as the links may have been temporarily unavailable, outdated, or directed to a site which had since been deleted. Nevertheless, the existence of onion links on the surface web shows a certain level of promotion and encouragement of the dark web among incel members on the surface web.

In addition, it is worth noting that some of the discovered onion links are imageboards. Imageboards have been long frequented by members of the incel community for their anonymity and poor moderation~\cite{Sparby-EM2017}. It is unsurprising that these results show incels expressing interest in visiting such sites, as past research has uncovered incel activity in imageboards such as 4Chan~\cite{Papasavva-A2020}, as well as Alek Minassian's admission to using 4Chan to communicate with other incels prior to his attack~\cite{Regehr-K2022}. We could speculate that the use of imageboards on the dark web can utilise the anonymity offered by the Tor network, supported by the previous results demonstrating the incels' concerns regarding censorship. Further, the rhetoric of these imageboards is notoriously toxic, which only encourages users to seek greater anonymity to hide their offensive posts.

It has been suggested that the motivations of wanting to mirror a site on the dark web are: 1) to create cloned websites to illicitly collect personal information~\cite{Techerati-2015}; 2) to preserve information in case a site is hacked~\cite{Weimann-G2016}; and 3) as an attempt to avoid censorship~\cite{bbc_darkweb}.

\subsubsection{Migration from the Surface Web to the Dark Web}

The use of dark web search engines did not uncover any incel-specific forums. Instead, consistent with the native searches on incels.net, several more imageboards were uncovered. These include the imageboard EndChan, on which Philip Manshaus (the perpetrator of the Al-Noor Islamic Centre firearms attack) had posted to express his desire to start a race war~\cite{Crawford-B2021}. The /incel/ board on EndChan acted as a board for incels who have been banned from other sites in their community, though activity was limited with just a total of 23 posts. Additionally, there was a forum found called `Dark Net Forum', though membership required payment, meaning it was not possible to investigate this further and the degree to which incel activity exists on this platform is unknown.

Compared with the incel activity reported in Section~\ref{sec:comparing_analysis_results}, little incel activity was discovered on the dark web. The significant difference identified in this study might suggest that the claims made about the migration to the dark web is likely untrue. Nevertheless, the growing concerns within the incel community regarding the censorship may drive members of the community to the dark web in the near future.

\section{Broader Perspectives and Ethics}
\label{sec:broader_perspective_ethics}

Our findings of consistently negative sentiment of posts on incel.is suggest that the online incel community is hateful at its core, and it may be inevitable that this will add to the adverse connotations already surrounding the community. Nevertheless, the findings are significant and must still be shared to remind readers of the potential harm that can arise from the incel community, and emphasises the need for constant monitoring considering the rapid evolution and migration of the community. As outlined in the paper, a major finding is that the community is yet to find its footing on the dark web. However, their concerns about moderation of their forums has led to discussion of finding ways to evade intervention, such as an eventual shift to the dark web. Regular monitoring of the dark web must therefore be continuously performed to uncover various online congregations of incels.

\subsection{Ethical Consideration}

The most prevalent ethical consideration regarding this work is the identity of individuals in the data we collected. If a person were to be identified, there may be real-world repercussions of the posts they make, considering the aggression and violence with which some individuals communicated. One example of the desire to retaliate to the behaviour of incels is the r/inceltears subreddit, on which content from incels.is is shared and ridiculed. Such desires may permeate beyond the online sphere to an individual's offline life if they were to be identified. To avoid such consequences, no usernames or direct quotes are included in this paper. Further, all results collected were stored on an encrypted, password-protected storage to which only the authors of this paper had access, and any files shared containing this data was shared over secure encrypted file sharing sites. The dataset will not be released for public access to further protect the anonymity of those involved in the forum. The study was approved by the Ethics Officer at the [ANONYMISED UNIVERSITY ETHICS COMMITTEE].

In addition to the above ethical consideration, to ensure that our web scraping based data collection was conducted properly, we investigated the robots exclusion protocol~\cite{Koster-M1996} for both incels.is and incels.net.
To use this protocol, a site will typically define specific rules in a file named `robots.txt', to let robots/crawlers know of any restrictions when crawling their website. Analysis of both incels.is and incels.net revealed no existence of a `robot.txt' file, indicating the web site did not declare any restrictions.

\section{Conclusion and Future Work}
\label{sec:conclusion}

This research provides novel insights into the behaviour of users banned from the online incel community. By analysing the activity of banned users on incels.is in 4 years (2017-21), we found that there is a correlation between the number of posts made by banned users and the number of users banned during that time period. It was also shown that the users who are banned react to external events, such as real-world attacks committed by incels and the global pandemic. Sentiment analysis showed a generally negative sentiment of banned users and some insights about how their emotional status may have related to a ban. Topical modelling led to insights on the topics banned users often discussed, shedding lights on why they were banned and their general behaviours as part of the online incel community.

This work has been enlightening with regards to understanding the efficacy of internal moderation measures of the online incel community. It has shown that the activity leading to users getting banned is primarily carried out to protect the identity of the incel as opposed to reducing harm within the community. In fact, the harm caused by the community has been further demonstrated through the number of users who were banned out of their own choice, due to the detrimental impacts the forum has on their mental health. Through this discovery, this research has also contributed to the understanding of the characteristics of the incels by providing further evidence into the status of their mental health.

This work also sought to substantiate claims that the incel community has moved to the dark web in an attempt to find greater anonymity. These claims have been proven false with this study, though there is a requirement to continuously study the activity on the dark web as it has been shown that the community may take such measures in the future amidst concerns of censorship.

The results reported in the paper have wider implications. For instance, we observed some users being banned due to posts involving arguably illegal content,  which may suggest that legal measures such as the UK's proposed Online Safety Bill may not be as effective as we hoped in reducing the harm in the online incel community. This calls for the consideration of a wider range of measures to managing harms connected to the online incel community.

\bibliography{main}

\end{document}